\documentclass{lib/GEMINI_Workshop/vgtc}                          

\graphicspath{{figures/}{pictures/}{images/}{./}{lib/CHI}{lib/GEMINI_Workshop}} 

\usepackage{times}                     

\usepackage{tabu}                      
\usepackage{booktabs}                  
\usepackage{lipsum}                    
\usepackage{mwe}                       
\usepackage{subfig}
\usepackage{enumitem}

\usepackage{mathptmx}                  

\onlineid{0}

\vgtccategory{Research}

\vgtcinsertpkg

\newcommand{\Central}{\textsc{Central}}
\newcommand{\Eccentric}{\textsc{Eccentric}}

\newcommand{\Manual}{\textsc{Manual}}
\newcommand{\Perimetry}{\textsc{Perimetry}}

\newcommand{\CentralManual}{\textsc{Central Manual}}
\newcommand{\EccentricManual}{\textsc{Eccentric Manual}}
\newcommand{\CentralPerimetry}{\textsc{Central Perimetry}}
\newcommand{\EccentricPerimetry}{\textsc{Eccentric Perimetry}}

\title{Measuring Effective Field of View in Virtual Reality}

\author{Jinghui Hu\thanks{e-mail: j.hu23@lancaster.ac.uk}\\ %
        \scriptsize Lancaster University %
\and Hock Siang Lee\thanks{e-mail: h.s.lee3@lancaster.ac.uk}\\ %
        \scriptsize Lancaster University %
\and Hans Gellersen\thanks{e-mail: h.gellersen@lancaster.ac.uk}\\ %
      \parbox{1.4in}{\scriptsize \centering Lancaster University \\ Aarhus University}}

\teaser{
  \centering
  \includegraphics[width=0.75\linewidth]{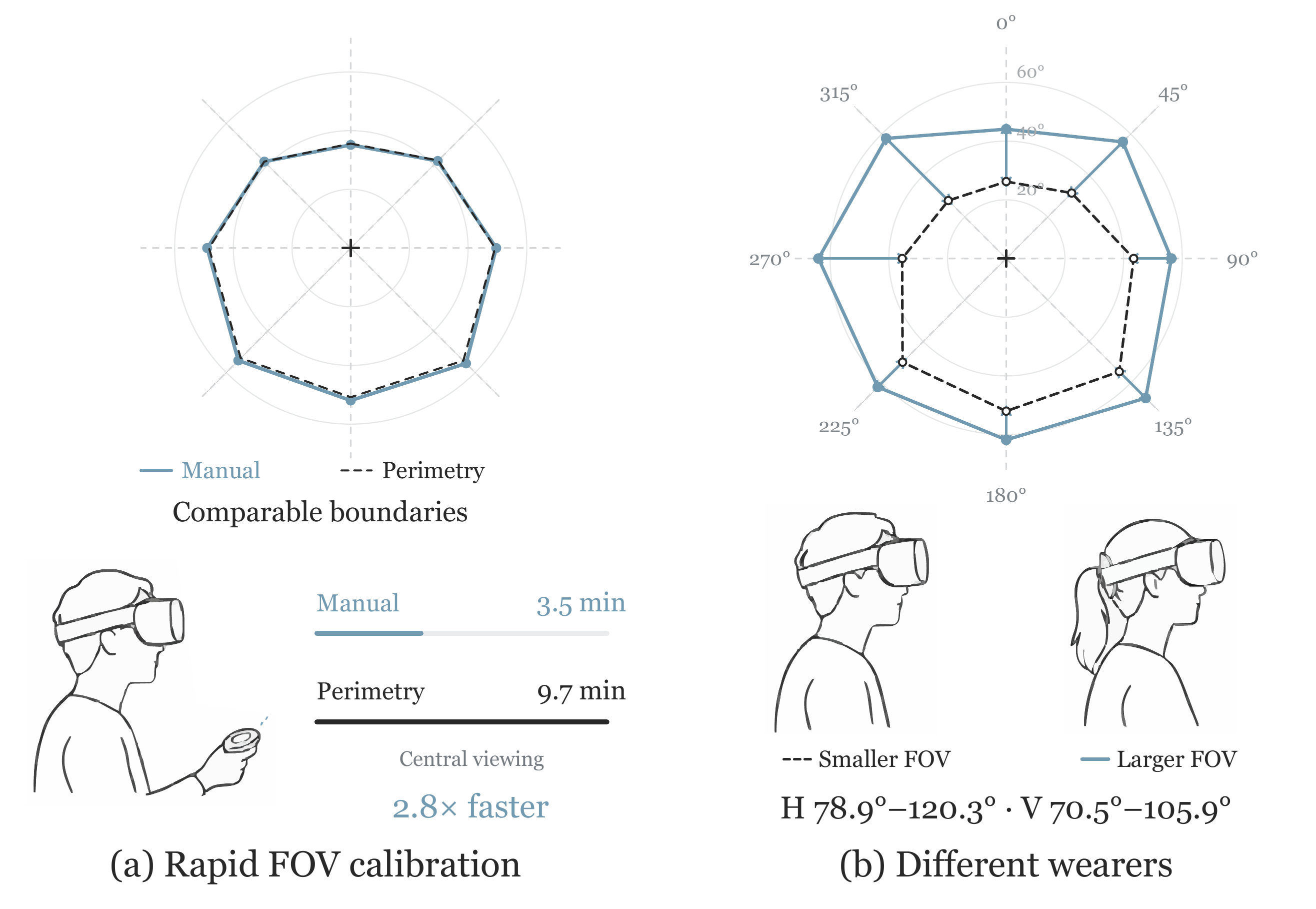}
  \caption{Effective field of view (FOV) during central fixation on the Meta Quest Pro (Study~1). (a) Manual adjustment and perimetry yielded similar mean boundaries, taking 3.5 and 9.7 minutes on average, respectively. (b) Across 24 wearers, manually measured FOV ranged from $78.9^\circ$ to $120.3^\circ$ horizontally and from $70.5^\circ$ to $105.9^\circ$ vertically.}
  \label{fig:teaser}
}

\abstract{
    The field of view (FOV) reported for a VR headset can differ from what a wearer sees. We measured \emph{effective FOV}, the angular extent of the virtual scene visible to a wearer, in two studies. In Study~1, 24 participants used manual adjustment and perimetry on a Meta Quest Pro. Effective FOV varied across participants and decreased when they looked towards the display edge.
    Manual adjustment was faster than perimetry and yielded equivalent estimates within $\pm2^\circ$ when averaged across bearings. In Study~2, eight returning participants showed a similar gaze effect on a Vive Pro Eye and additional variation across Quest Pro fittings. We provide guidelines for VR researchers on when to measure effective FOV, when to require and verify central fixation, and how to place peripheral stimuli.
} 


\begin{document}


\firstsection{Introduction}

\maketitle

The field of view (FOV) reported by a virtual reality (VR) headset manufacturer does not necessarily describe what an individual wearer can see~\cite{sauer_assessment_2022}. The visible field depends on the geometry of the displays, lenses, and eyes, including eye relief, interpupillary distance, and headset placement~\cite{wheelwright2018field}. Users wearing the same headset may therefore experience different FOVs.
We define \textit{effective FOV} as the angular extent of the displayed virtual scene visible to an individual with both eyes open, under specified headset-fit and gaze conditions. This encompasses the combined field available to either eye.

Knowing this effective FOV is important for HCI and VR studies involving peripheral vision, FOV manipulation, gaze-based interaction, remote collaboration, etc. Researchers need to establish whether peripheral stimuli are visible to each participant, how much of the visible field an experimental manipulation affects, and where interaction targets can be placed. Manufacturer specifications alone cannot establish these individual visibility boundaries.

In principle, effective FOV could be estimated from a sufficiently detailed model of the headset optics and the wearer’s eye geometry and position~\cite{lynn2020measuring}. In practice, the necessary optical and display parameters may be difficult to obtain. Wearer-specific parameters require additional measurements, and some, such as eye relief and eye position relative to the lenses, depend on headset fit and can change when the headset is repositioned. These limitations motivate a rapid method for measuring effective FOV directly while the participant is wearing the headset.

A further question is whether effective FOV depends on gaze direction. As the eyes rotate, the pupils change position relative to the headset optics, potentially altering the visible field. A measurement taken while looking straight ahead may therefore differ from one taken while looking towards peripheral content. This distinction matters when users shift their gaze towards a stimulus initially seen in peripheral vision. Alongside evaluating a rapid measurement method, we investigate whether effective FOV differs between central and eccentric viewing, how large these differences are, and whether they persist across headset fittings and devices.

In Study~1, 24 participants measured their effective FOV along eight bearings on a Meta Quest Pro using \Manual{} adjustment and \Perimetry{}, while looking straight ahead (\Central{}) or towards the tested edge (\Eccentric{}). In Study~2, eight participants returned for repeated Quest Pro fittings and measurements on a Vive Pro Eye.

We make four contributions.
\begin{itemize}
    \item We evaluate a rapid manual adjustment method (Figure~\ref{fig:teaser}a). It was faster than perimetry and yielded equivalent estimates within $\pm2^\circ$ when averaged across bearings.
    \item We quantify how effective FOV varies between wearers of the same headset (Figure~\ref{fig:teaser}b) and between fittings for the same wearer.
    \item We show that looking towards the edge reduced horizontal FOV by $12.6^\circ$ and vertical FOV by $5.0^\circ$ on average in Study~1. In Study~2, mean radial boundaries moved inwards by $5.4^\circ$ on the Quest Pro and $5.8^\circ$ on the Vive Pro Eye.
    \item We provide guidelines for researchers on when to control gaze, how to verify fixation and how to use individual FOV measurements to place stimuli and set FOV restrictions (Section~\ref{sec:fov_guidance}).
\end{itemize}

\section{Related Work}

\subsection{Defining Effective FOV}
Field of View is the extent of the observable area or world one can see at any given moment.
Vision science further narrows this with useful FOV, a smaller region within the full visual field from which a person can actually extract and use information for a task~\cite{Wood2014UsefulFieldView}.
In VR, different kinds of FOVs have been used relatively interchangeably.
3D and VR rendering technologies often use rendered FOV, which represents how much of the virtual scene is rendered by the GPU~\cite{ISO2021RenderedFOV, Meta2018AsymmetricFieldView}.
Meanwhile, VR headset manufacturers often report the smaller optical FOV instead, which is the extent of the rendered virtual scene that remains visible through the headset's lenses~\cite{sauer_assessment_2022}.
However, optical FOV can be mistaken for a fixed property of the headset or its lenses, even though what a wearer actually sees can be affected by differences in facial geometry, pupil position, and headset fit.
We therefore use effective FOV, which represents what a user actually sees through a headset.

\subsection{Factors Affecting Effective FOV}\label{subsec:What_Is_FOV_Affected_By}
The most direct influence on effective FOV is the headset's design and the lenses it uses. 
Larger lenses and eye tubes generally support a wider FOV.  Canting the displays and lenses outward, rather than keeping them parallel, can further widen the horizontal extent~\cite{LaValle2023VirtualReality, Valve2019IndexFOV}.
Shorter focal length lenses also increase the angle of view.
Different lens designs also produce different eye-boxes, the 3D space which the pupil must sit to see a sharp, undistorted image~\cite{LaValle2023VirtualReality, Xiong2021AugmentedRealityVirtual, cholewiak_perceptual_2020}.

Where the pupil actually sits within that eye box also affects effective FOV, which depends on facial geometry and headset fit at several levels.
Across different wearers, headsets are often designed for a relatively narrow range of facial shapes, and tend to fit poorly on glasses wearers~\cite{Valve2019IndexFOV} and on those with smaller or more feminine facial structures~\cite{Du2026PopulationspecificErgonomicDesign, Stanney2020VirtualRealitySexist}.
Effective FOV can also differ between separate fittings of the same headset on the same wearer.
Variation in eye relief, the headset's IPD relative to the wearer's own IPD, or a headset sitting slightly tilted or rotated on the head can each offset the eye from the centre of its eye box in a different way each time the headset is put on~\cite{sauer_assessment_2022, Xiong2021AugmentedRealityVirtual}.
Even within a single fitting, effective FOV can change. 
The headset can shift on the head during use, especially during sudden movements, intense activity~\cite{Ge2023DynamicStabilityVR}, or when turning while resting the head against a surface~\cite{Wu2025HeadTurnerEnhancingViewing}.
The eyes can also move independently of the headset. 
As the eyes look around, the pupils move within the eye box, changing how much of the display remains visible~\cite{Chang2020NextgenerationVRAR, Xiong2021AugmentedRealityVirtual}. 

\subsection{Why Effective FOV Matters}
Effective FOV shapes both how VR users perceive their environment and how they act within it. 
On the perceptual side, restricting or expanding FOV affects cybersickness~\cite{Chang2020VirtualRealitySickness}, spatial navigation~\cite{Hassan2007WhatMinimumField}, distance perception~\cite{masnadi2022effects, Kelly2023DistancePerceptionVirtual}, presence~\cite{Jicol2023RealismFieldView}, and how users perform visual search~\cite{David2021ImportancePeripheralVision, Cao2008PeepholePointingModeling}. 

Effective FOV also shapes how techniques and systems are designed. 
Foveated rendering, which reduces image quality in the periphery~\cite{Guenter2012Foveated3DGraphics}, interfaces that place cues or information near the display edge~\cite{choi_kuiper_2022}, and techniques that classify content as in view versus out of view~\cite{Lee2024SnapPursuitGain, Patney2016FoveatedRenderingGazetracked}, often rely on a fixed threshold.
Additionally, some systems and techniques use regions just outside a user's natural viewing angle, or eye eccentricity, to drive interactions such as selection~\cite{Sidenmark2021RadiEyeHandsFreeRadial} and viewport rotation~\cite{Lee2024SnapPursuitGain,lee2026looking}. 
These approaches often assume FOV is a constant property of the headset, but as explained in \autoref{subsec:What_Is_FOV_Affected_By}, effective FOV can change between users, headset fittings, and more. 

\subsection{Measuring Effective FOV in VR}


Wearer-specific effective FOV is rarely measured directly in VR research. Lynn et al.~\cite{lynn2020measuring} estimated headset FOV from physical and optical characteristics, which required detailed headset parameters. Prior work has also compared the visible extent of head-mounted displays with manufacturer-reported FOV, often by adapting procedures from visual-field testing~\cite{sauer_assessment_2022}. Perimetry~\cite{johnson2011history} was originally developed to measure the human visual field by asking an observer to maintain fixation while detecting stimuli presented at different locations. In kinetic perimetry~\cite{johnson1987optimal}, a stimulus moves along a meridian from an unseen to a seen region, or vice versa, and the transition point is used to estimate the visual-field boundary.

We adopt this boundary-finding principle but use it specifically to measure effective FOV rather than visual sensitivity or to produce a clinical visual-field map. This provides a systematic way to measure effective FOV, but repeated inward and outward sweeps across multiple directions make it relatively time-consuming. We therefore investigate whether allowing users to directly adjust a stimulus to their perceived visibility boundary can provide comparable estimates more efficiently in Study~1.


\section{Study 1: Effective Field-of-View Measurement}\label{sec:Study_1}

We conducted a $2 \times 2$ within-participant study with two factors: \textbf{Viewing} (\Central{} vs.\ \Eccentric{}) and \textbf{Method} (\Perimetry{} vs.\ \Manual{}). This resulted in four conditions: \textbf{\Central{} \Perimetry{}}, \textbf{\Eccentric{} \Perimetry{}}, \textbf{\Central{} \Manual{}}, and \textbf{\Eccentric{} \Manual{}}. The study investigated (1) individual differences in effective field of view (FOV), (2) differences between \Central{} and \Eccentric{} FOV, and (3) whether the \Manual{} method could reproduce FOV estimates obtained using the \Perimetry{} method.

\subsection{Participants}
We recruited 24 participants (12 male, 12 female), aged 21–45 years ($M = 27$, $SD = 5.6$). All 24 participants reported no eye or neurological conditions that could affect their visual field or eye movements. 4 had normal vision without correction, while 20 had corrected-to-normal vision via glasses. Regarding VR experience, 16 participants (66\%) had used VR five times or fewer, including 4 who had never used VR. Five participants (21\%) reported using VR often, and 3 (12.5\%) reported very frequent VR use. Eye-dominance testing indicated right-eye dominance in 15 participants, no clear eye dominance in 2, and left-eye dominance in 7.

\subsection{Apparatus}\label{subsec:study1:Apparatus}
We developed an application in Unity 2021.3.45f2 to measure effective FOV using manual adjustment and perimetry. We ran it on a computer with an Intel Core i7-12700 CPU, 16 GB of RAM, and an NVIDIA GeForce RTX 3070 Ti GPU. 
The study used a Meta Quest Pro VR HMD, which has integrated eye tracking and has a reported 111.24\textdegree{} diagonal FOV, 1800$\times$1920-pixel resolution per eye, and a 90 Hz refresh rate.


\subsection{Task} 
\begin{figure}[t]
    \centering
    \subfloat{
        \includegraphics[width=0.22\textwidth]{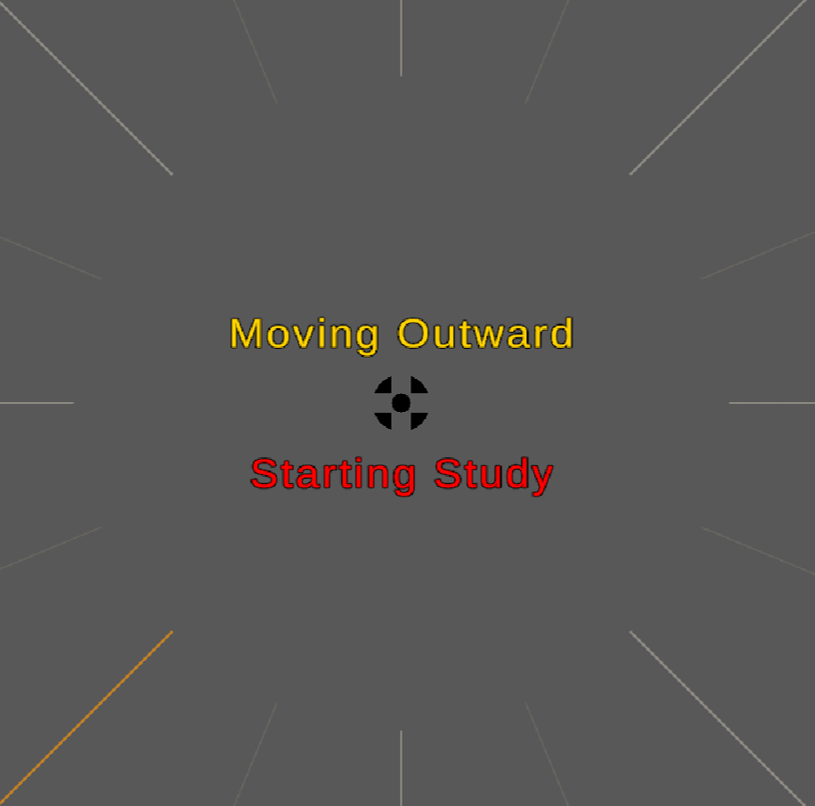}
    }
    \subfloat{
        \includegraphics[width=0.22\textwidth]{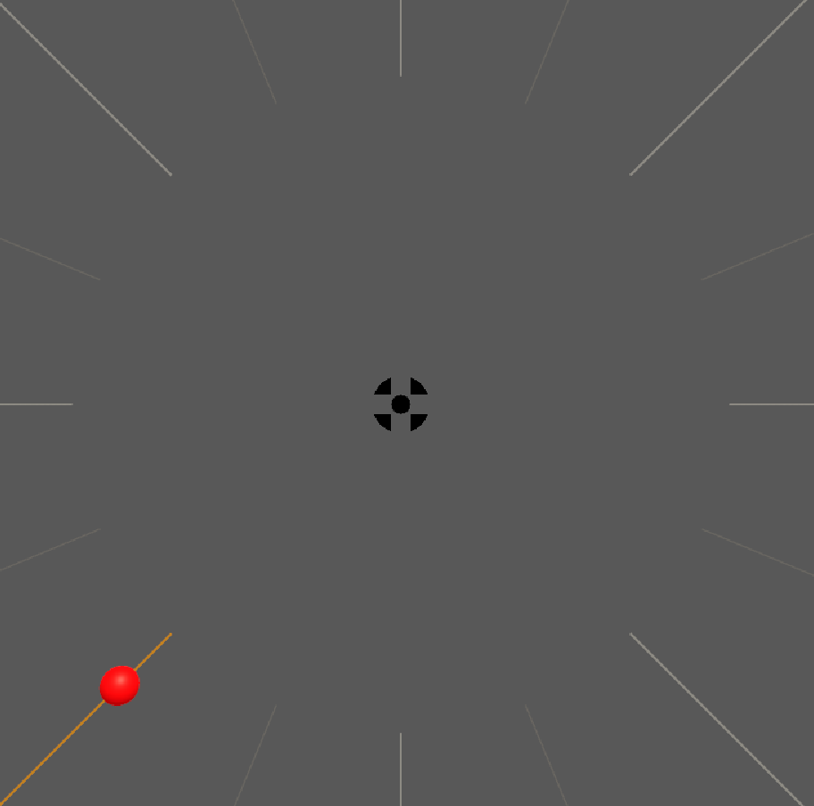}
    }
    \caption{Participant’s view before (left) and after (right) task onset. Before the task begins, the yellow line and accompanying text in the left image indicate the stimulus location and direction of movement, allowing participants to preemptively allocate attention to the relevant area. During the task, the text disappears to minimise distraction, and a red sphere with a visual size of 0.8\textdegree{} appears as the moving stimulus. The centre fixation indicator with a visual size of 4\textdegree{} appears only during the \Central{} conditions.}
    \label{fig:task_view}
\end{figure}

\begin{figure}
    \centering
    \begin{minipage}{0.30\textwidth}
        \centering
        \textbf{\Perimetry{}}
        \subfloat[]{
            \includegraphics[width=0.5\textwidth]{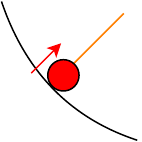}
        }
        \subfloat[]{
            \includegraphics[width=0.5\textwidth]{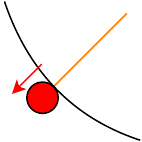}
        }
    \end{minipage}
    \hspace{0.08\textwidth}
    \begin{minipage}{0.15\textwidth}
        \centering
        \textbf{\Manual{}}
        \subfloat[]{
            \includegraphics[width=\textwidth]{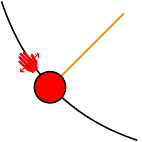}
        }
    \end{minipage}
    \caption{Ideal stopping locations (red) for the \Perimetry{} condition when the stimulus moves inwards (a) or outwards (b), and for the \Manual{} condition (c). The arc represents the perceived boundary of the participant’s VR visual field.}
    \label{fig:ideal_stopping_locations}
\end{figure}

Our task measured the boundary of their VR visual field along eight radial bearings, spaced 45\textdegree{} apart to cover the full 360\textdegree{} field (\autoref{fig:task_view}).
At each bearing, the boundary was measured under all combinations of Measurement Method (\Manual{}, \Perimetry{}) $\times$ Viewing Condition (\Central{}, \Eccentric{}).

In the \textbf{\Perimetry{}} condition, adapted from prior VR perimetry work~\cite{sauer_assessment_2022}, participants stopped a stimulus moving inward or outward once it fully crossed the boundary of their visual field (\autoref{fig:ideal_stopping_locations}(a)(b)).
We refer to this condition as Perimetry for brevity, as it follows the fixation-and-stimulus principle of visual-field perimetry. However, our task does not measure differential light sensitivity or produce a clinical visual-field map. Instead, it uses moving stimuli only to estimate the angular boundary of the visible region.
Each \Perimetry{} trial measured either inward or outward, and the pair was averaged to yield a single boundary measurement. 
In the \textbf{\Manual{}} condition, participants instead controlled the stimulus position along a fixed axis until its centre intersected the boundary of the visual field (\autoref{fig:ideal_stopping_locations}(c)), with each trial yielding a direct boundary measurement.

In \textbf{\Central{}} trials, participants had to maintain fixation on a central indicator during the task. 
In \textbf{\Eccentric{}} trials, participants were instructed to direct their gaze towards the corresponding edge. 
Eye tracking was used as a coarse compliance check: trials were restarted if gaze left the central 8\textdegree{} in \Central{} trials, or entered the central 16\textdegree{} in \Eccentric{} trials\footnote{The eccentric threshold could have been set higher, but eye tracking accuracy and precision degrade substantially towards the edge of the HMD's FOV~\cite{schuetz2022eye}.}. Because the stimuli were salient and the expected stopping locations were designed to match each viewing condition (\autoref{fig:ideal_stopping_locations}), participants could readily direct their gaze as instructed without requiring precise gaze-contingent enforcement.

Each of the four Measurement Method $\times$ Viewing Condition combinations (\Central{} \Perimetry{}, \Eccentric{} \Perimetry{}, \Central{} \Manual{}, \Eccentric{} \Manual{}) was measured three times per bearing.

\subsection{Procedure} 
Participants first completed pre-study demographic questionnaires. 
Then the experimenter would give instructions on the procedure and different conditions. 
Then they were asked to watch a headset fitting video for the Meta Quest Pro headset\cite{MetaQuest2022HowWearYour}. 
Participants put on the headset and adjusted the headset position, tightness, IPD and distance between their eyes and the lens, using the standardised fitting procedure. 
After adjustment, participants reported their IPD value from the headset. Because the Meta Quest Pro headset had open gaps between the user's face and lens, the experimenter measured their eye relief using a calliper directly from the gap.
Eye tracking was then calibrated before participants began the four experimental conditions. 
Each condition comprised three passes through the tested meridians, with meridian order independently randomised within each pass. For the \Perimetry{} conditions, inward and outward measurements were conducted as separate sub-blocks, and meridian order was independently randomised within each sub-block. Condition order was counterbalanced along three dimensions: \textbf{Method} (\Perimetry{} vs.\ \Manual{}), \textbf{Viewing} (\Central{} vs.\ \Eccentric{}), and, within \Perimetry{}, \textbf{approach direction} (inward vs.\ outward). The inward/outward order was kept consistent across \Central{} \Perimetry{} and \Eccentric{} \Perimetry{} for each participant, and the inward and outward sub-blocks belonging to the same viewing condition were kept adjacent. This resulted in eight counterbalancing sequences. Participants were given a short break after each condition while keeping the headset on. The headset was removed only after all four conditions had been completed. After each condition, participants rated two questions on 7-point scales: ``Overall, how difficult or easy was the task to complete?'' (\emph{Very difficult} to \emph{Very easy}), and ``How confident are you that you accurately identified the boundary of what you could see?'' (\emph{Very unconfident} to \emph{Very confident}). Condition completion time was also recorded. In total, the study took approximately 30 minutes.

\subsection{Results}

We analysed measured FOV boundary extent in degrees using a linear mixed-effects model, with the Viewing condition, measurement Method, Bearing, and all interactions as fixed effects. 
Participant was included as a random intercept to account for repeated measurements, with an additional participant-by-bearing random intercept to account for individual differences in FOV shape across bearings. 
For each participant, condition, and bearing, the three repetitions were averaged before analysis; for Perimetry, inward and outward estimates were first averaged within repetition.
The model was fitted to 768 observations from 24 participants. 
Joint Wald $\chi^2$ tests were used for omnibus effects, followed by bearing-by-bearing comparisons specified in advance to localise differences between viewing conditions and measurement methods. 
These comparisons were conducted at the participant level and Holm-corrected within each family of eight bearings. 
Omnibus tests are summarised in Table~\ref{tab:lmm_omnibus}, with the bearing-wise comparisons reported in Table~\ref{tab:bearing_contrasts}.

\subsubsection{Effective FOV Across Viewing Conditions}
\begin{figure}[t]
    \centering
    \includegraphics[width=0.7\columnwidth]{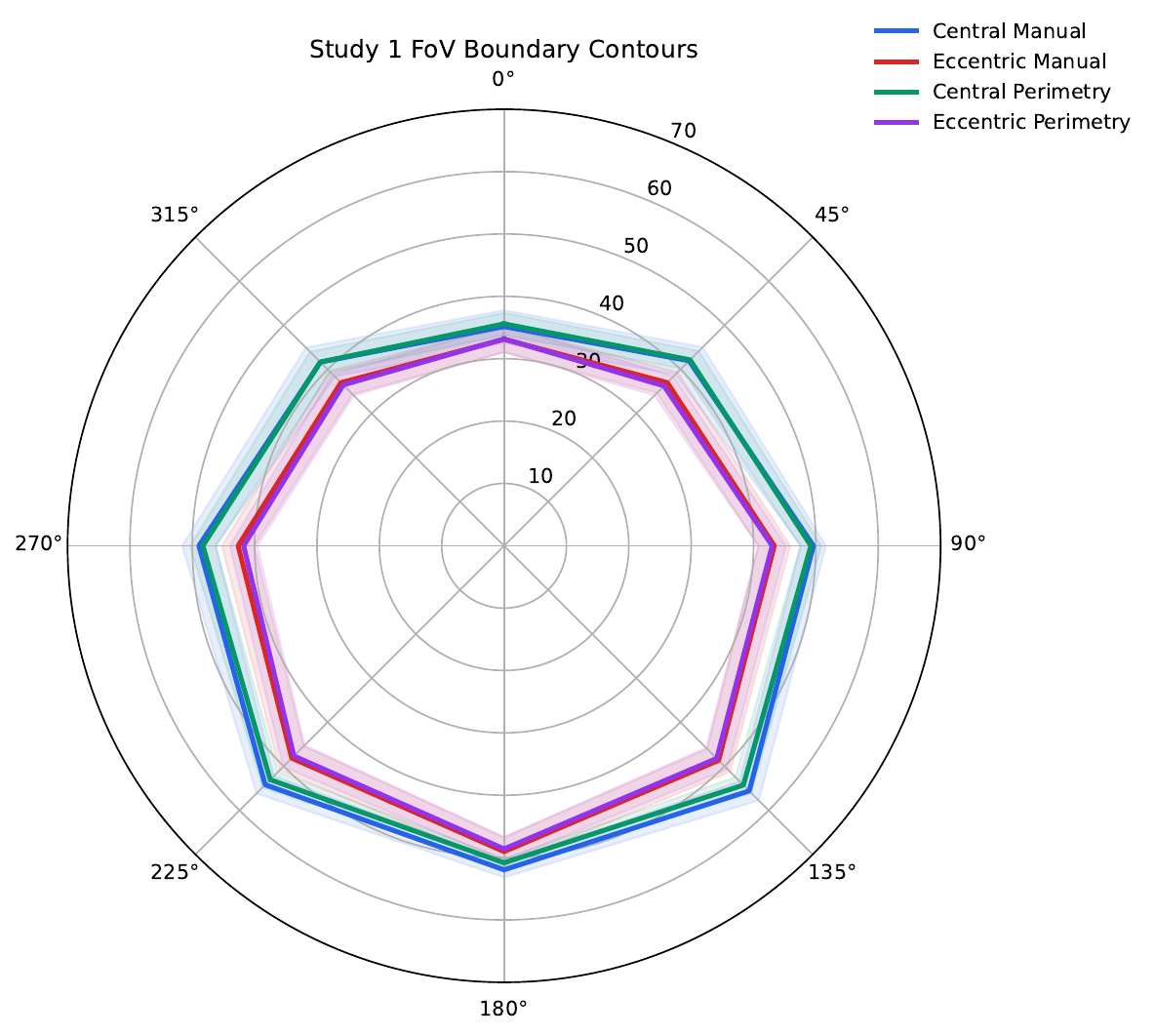}
    \caption{Group-level effective FOV boundary contours across the eight
    bearings for the four viewing and measurement conditions. Shaded regions
    show 95\% CI.}
    \label{fig:group_fov_contours}
\end{figure}

\begin{table}[t]
\caption{Omnibus tests from the linear mixed-effects model of measured
FoV boundary.}
\label{tab:lmm_omnibus}
\centering
\small
\begin{tabular}{@{}lrrl@{}}
\toprule
\textbf{Effect} & \boldmath$\chi^2$\unboldmath & \textbf{df} & \textbf{$p$} \\
\midrule
Viewing
    & 634.29 & 1 & \textbf{$<.001^{***}$} \\

Method
    & 5.93 & 1 & \textbf{$.015^{*}$} \\

Bearing
    & 908.29 & 7 & \textbf{$<.001^{***}$} \\

Viewing $\times$ Method
    & 0.003 & 1 & $.956$ \\

Viewing $\times$ Bearing
    & 63.47 & 7 & \textbf{$<.001^{***}$} \\

Method $\times$ Bearing
    & 3.43 & 7 & $.842$ \\

Viewing $\times$ Method $\times$ Bearing
    & 2.51 & 7 & $.926$ \\
\bottomrule
\end{tabular}

\vspace{2pt}
\end{table}

\begin{table}[t]
\caption{Participant-level bearing-wise contrasts for viewing
condition and measurement method.}
\label{tab:bearing_contrasts}
\centering
\scriptsize
\setlength{\tabcolsep}{5pt}
\begin{tabular}{@{}rrrrl@{}}
\toprule
\textbf{Bearing} &
\textbf{Estimate ($^\circ$)} &
\textbf{SE} &
\boldmath$t(23)$\unboldmath &
\boldmath$p_{\mathrm{Holm}}$\unboldmath \\
\midrule

\multicolumn{5}{@{}l}{\textit{Eccentric Manual $-$ Central Manual}} \\

$-135^\circ$ & -6.03 & 0.85 & -7.13 & \textbf{$<.001$} \\
$ -90^\circ$ & -6.29 & 0.78 & -8.01 & \textbf{$<.001$} \\
$ -45^\circ$ & -4.65 & 1.25 & -3.72 & \textbf{$.003$} \\
$   0^\circ$ & -2.03 & 1.16 & -1.76 & $.092$ \\
$  45^\circ$ & -4.95 & 1.23 & -4.03 & \textbf{$.002$} \\
$  90^\circ$ & -6.27 & 0.62 & -10.11 & \textbf{$<.001$} \\
$ 135^\circ$ & -6.93 & 0.72 & -9.65 & \textbf{$<.001$} \\
$ 180^\circ$ & -2.92 & 0.91 & -3.21 & \textbf{$.008$} \\

\addlinespace
\multicolumn{5}{@{}l}{\textit{Eccentric Perimetry $-$ Central Perimetry}} \\

$-135^\circ$ & -5.38 & 0.78 & -6.89 & \textbf{$<.001$} \\
$ -90^\circ$ & -6.54 & 0.66 & -9.88 & \textbf{$<.001$} \\
$ -45^\circ$ & -5.19 & 0.64 & -8.11 & \textbf{$<.001$} \\
$   0^\circ$ & -2.43 & 0.91 & -2.68 & \textbf{$.019$} \\
$  45^\circ$ & -5.91 & 0.60 & -9.92 & \textbf{$<.001$} \\
$  90^\circ$ & -6.21 & 0.54 & -11.43 & \textbf{$<.001$} \\
$ 135^\circ$ & -6.03 & 0.67 & -8.97 & \textbf{$<.001$} \\
$ 180^\circ$ & -2.22 & 0.78 & -2.84 & \textbf{$.019$} \\

\midrule
\multicolumn{5}{@{}l}{\textit{Manual $-$ Perimetry under Central viewing}} \\

$-135^\circ$ & 1.14 & 0.52 & 2.18 & $.316$ \\
$ -90^\circ$ & 0.63 & 0.72 & 0.88 & $1.000$ \\
$ -45^\circ$ & -0.02 & 0.87 & -0.02 & $1.000$ \\
$   0^\circ$ & -0.45 & 0.73 & -0.61 & $1.000$ \\
$  45^\circ$ & -0.22 & 0.91 & -0.24 & $1.000$ \\
$  90^\circ$ & 0.40 & 0.50 & 0.80 & $1.000$ \\
$ 135^\circ$ & 1.33 & 0.66 & 2.00 & $.400$ \\
$ 180^\circ$ & 1.13 & 0.63 & 1.79 & $.518$ \\

\addlinespace
\multicolumn{5}{@{}l}{\textit{Manual $-$ Perimetry under Eccentric viewing}} \\

$-135^\circ$ & 0.49 & 0.62 & 0.79 & $1.000$ \\
$ -90^\circ$ & 0.88 & 0.44 & 1.98 & $.476$ \\
$ -45^\circ$ & 0.52 & 0.68 & 0.76 & $1.000$ \\
$   0^\circ$ & -0.05 & 0.74 & -0.07 & $1.000$ \\
$  45^\circ$ & 0.74 & 0.58 & 1.29 & $1.000$ \\
$  90^\circ$ & 0.34 & 0.41 & 0.83 & $1.000$ \\
$ 135^\circ$ & 0.43 & 0.56 & 0.77 & $1.000$ \\
$ 180^\circ$ & 0.43 & 0.65 & 0.65 & $1.000$ \\

\bottomrule
\end{tabular}

\end{table}

\begin{figure*}[t]
    \centering
    \includegraphics[width=0.94\textwidth,trim=0 26bp 0 0,clip]{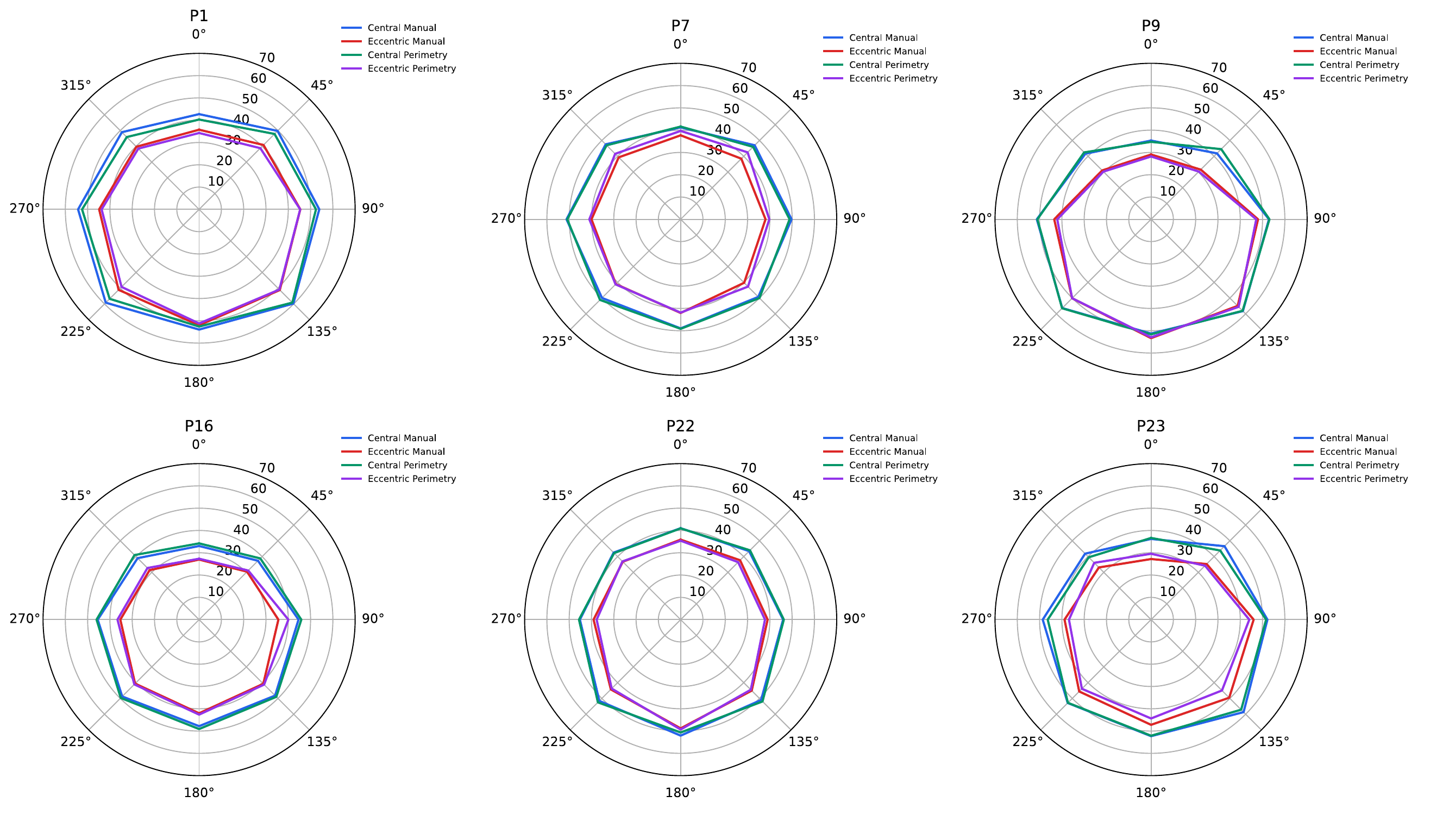}
    \caption{Effective FOV for six participants wearing the same Meta Quest Pro in Study~1. Each plot shows one participant's mean boundaries along eight bearings. Rings are spaced $10^\circ$ apart. Both methods generally yielded smaller FOVs when participants looked towards the edge (red and purple) than when they looked straight ahead (blue and green).}
    \label{fig:study1_examples}
\end{figure*}

As shown in Figure~\ref{fig:group_fov_contours}, FOV boundaries were generally smaller under \textsc{Eccentric} than \textsc{Central} viewing. The mixed-effects model confirmed a significant main effect of viewing condition, $\chi^2(1)=634.29$, $p<.001$, and substantial variation across bearings, $\chi^2(7)=908.29$, $p<.001$. The significant Viewing $\times$ Bearing interaction, $\chi^2(7)=63.47$, $p<.001$, indicated that the \textsc{Central}--\textsc{Eccentric} difference varied by direction (Table~\ref{tab:bearing_contrasts}).

Figure~\ref{fig:study1_examples} illustrates this variation for six participants. Across all 24 participants (Figure~\ref{fig:bearing_contrasts} and Table~\ref{tab:bearing_contrasts}), \Eccentric{} boundaries were significantly smaller than \Central{} boundaries at seven of eight bearings for \Manual{} (all except $0^\circ$) and at all eight for \Perimetry{}. The estimated \textsc{Eccentric}--\textsc{Central} difference ranged from $-2.03^\circ$ to $-6.93^\circ$ for Manual measurement and from $-2.22^\circ$ to $-6.54^\circ$ for Perimetry.

\subsubsection{Agreement Between \Manual{} and \Perimetry{} Measurements}
\begin{figure*}[t]
    \centering
    \includegraphics[width=0.8\textwidth]{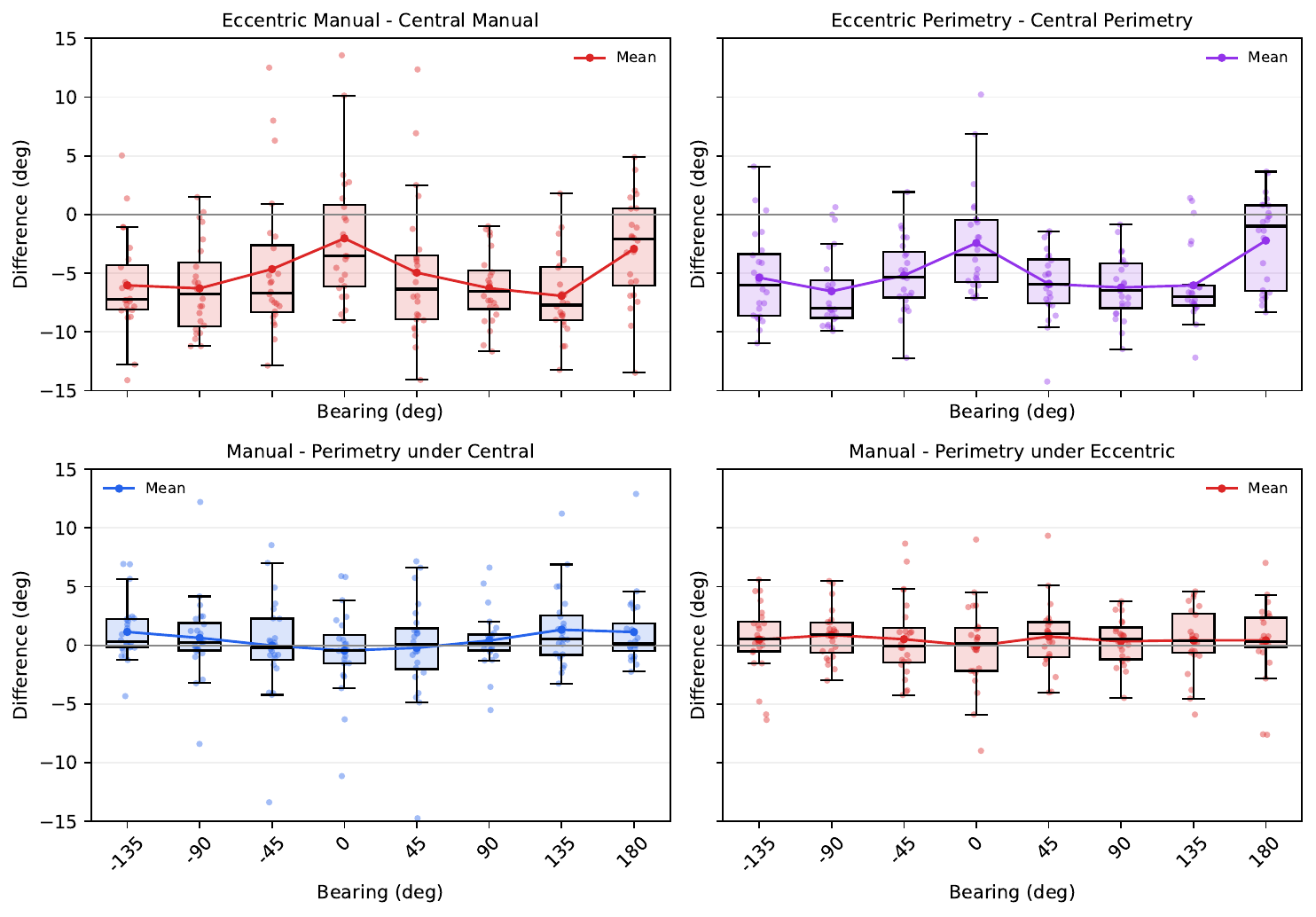}
    \caption{Participant-level boundary differences across bearings.
    The upper panels show the \textsc{Eccentric}--\textsc{Central}
    difference for Manual and Perimetry measurements. The lower panels show
    the Manual--Perimetry difference under \textsc{Central} and
    \textsc{Eccentric} viewing. Points show participant values, boxplots
    summarise their distributions, and the connected markers show the mean
    difference at each bearing.}
    \label{fig:bearing_contrasts}
\end{figure*}


There was a small but significant overall effect of measurement method. However, there was no Method $\times$ Bearing interaction, no Viewing $\times$ Method interaction, and no Viewing $\times$ Method $\times$ Bearing interaction (Table~\ref{tab:lmm_omnibus}). The small method-dependent offset therefore did not substantially vary with either viewing condition or bearing.

The bearing-wise comparisons further showed that Manual and Perimetry followed closely corresponding spatial patterns (Figure~\ref{fig:bearing_contrasts}, Table~\ref{tab:bearing_contrasts}). Under both \textsc{Central} and \textsc{Eccentric} viewing, none of the eight bearing-wise Manual--Perimetry comparisons remained significant after Holm correction. Differences ranged from approximately $-0.45^\circ$ to $1.33^\circ$ under \textsc{Central} viewing and from $-0.05^\circ$ to $0.88^\circ$ under \textsc{Eccentric} viewing.


To assess whether the remaining method difference was small enough for practical calibration, we conducted paired-samples TOST equivalence tests on participant-level FOV estimates averaged across bearings. We chose a \(\pm2^\circ\) equivalence margin as a practically small calibration tolerance, substantially smaller than the gaze- and participant-related FOV differences observed in our data. Under \textsc{Central} viewing, the mean Manual--Perimetry difference was \(0.49^\circ\), with a 90\% CI of \([-0.46^\circ, 1.44^\circ]\). Both one-sided tests were significant, \(p<.001\), establishing equivalence within the predefined margin. Under \textsc{Eccentric} viewing, the mean difference was \(0.47^\circ\), with a 90\% CI of \([-0.15^\circ, 1.09^\circ]\), both \(p<.001\). 

Together, these results show that Manual reproduced the spatial and viewing-condition patterns obtained with Perimetry and participant-level FOV estimates. 


\subsubsection{Individual Variation in Effective FOV}
\begin{figure*}[t]
    \centering
    \includegraphics[width=0.8\textwidth]{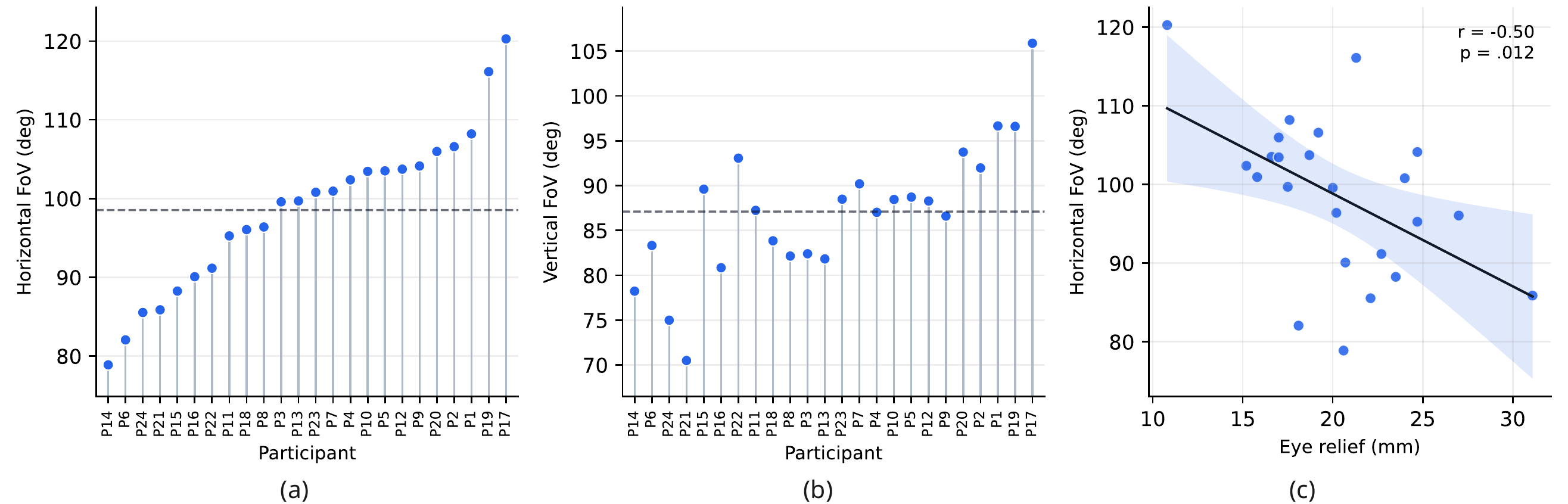}
    \caption{
    Individual variation in effective FOV in the \textsc{Central}--\textsc{Manual} condition.
    (a) Horizontal FOV and (b) vertical FOV for individual participants, ordered by horizontal FOV; dashed lines indicate the group means.
    (c) Relationship between eye relief and horizontal FOV. The solid line shows the linear regression fit, and the shaded region indicates the 95\% confidence interval.
    }
    \label{fig:individual-fov}
\end{figure*}

The mixed-effects model also indicated substantial participant-level variation.
The participant random intercept had a variance of
$14.68~\mathrm{deg}^2$ ($SD=3.83^\circ$), while the
participant-by-bearing component had a variance of
$5.66~\mathrm{deg}^2$ ($SD=2.38^\circ$).
This indicates that participants differed both in their overall effective
FOV extent and in the shape of the boundary across bearings (Figure~\ref{fig:study1_examples}).

To illustrate the magnitude of these differences in conventional FOV
measures, we examined the \textsc{Central}--\textsc{Manual} condition
(\autoref{fig:individual-fov}).
Horizontal FOV varied from
$78.9^\circ$ to $120.3^\circ$
($M=98.5^\circ$, $SD=10.2^\circ$), while Vertical FOV varied from $70.5^\circ$ to $105.9^\circ$
($M=87.1^\circ$, $SD=7.5^\circ$).
Thus, participants using the same headset and measurement procedure showed
spans of $35.4^\circ$ vertically and $41.4^\circ$ horizontally despite use of the same headset, viewing condition, and measurement procedure.

We further explored whether this variation was associated with eye relief.
Greater eye relief was associated with a smaller horizontal FOV
($r=-.50$, 95\% CI $[-.75,-.12]$, $p=.012$).
A similar association was observed using Spearman's rank correlation
($\rho=-.48$, $p=.018$), suggesting that the relationship was not dependent
solely on the assumptions of the Pearson correlation.



\subsubsection{Task Efficiency and Subjective Measures}

\begin{figure*}
    \centering
    \includegraphics[width=0.8\linewidth]{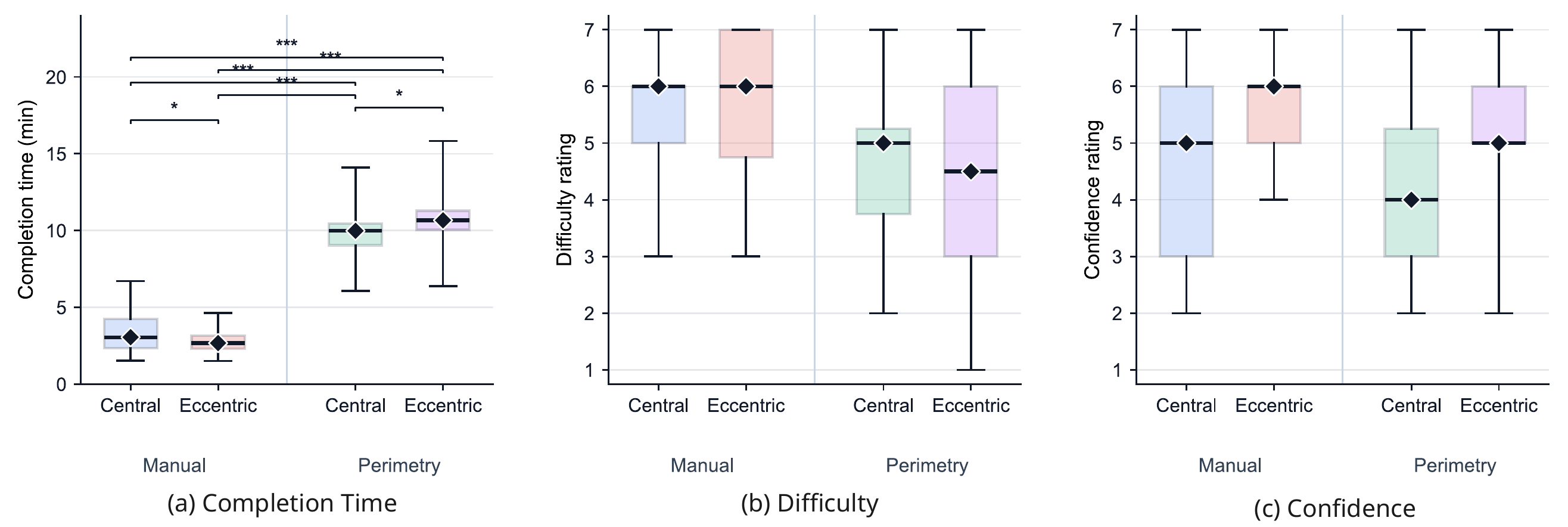}
    \caption{(a): Completion time. (b)(c) Perceived difficulty and confidence ratings (1--7), where 1 indicates \emph{very difficult}/\emph{very unconfident} and 7 indicates \emph{very easy}/\emph{very confident}. Boxes show the interquartile range with participant distributions summarised by the central markers. Central lines show means. Brackets indicate Holm-corrected pairwise differences in completion time.}
    \label{fig:completiontime}
\end{figure*}

\paragraph{Completion Time}

Completion time differed substantially between measurement methods. The Manual conditions took on average \(3.49\) min (\textsc{\Central{}}) and \(2.80\) min (\textsc{\Eccentric{}}), whereas the corresponding Perimetry conditions took \(9.72\) and \(10.59\) min, respectively. A \(2\times2\) repeated-measures ANOVA showed a strong main effect of measurement method, \(F(1,23)=214.74\), \(p<.001\), \(\eta_p^2=.903\), but no main effect of viewing condition, \(F(1,23)=0.13\), \(p=.722\), \(\eta_p^2=.006\). There was also a significant interaction between viewing condition and method, \(F(1,23)=14.42\), \(p<.001\), \(\eta_p^2=.385\).
Holm-corrected pairwise comparisons showed that \textsc{\CentralManual{}} took \(0.69\) min longer than \textsc{\EccentricManual{}} (\(p=.026\), \(d_z=.55\)), whereas \textsc{\EccentricPerimetry{}} took \(0.87\) min longer than \textsc{\CentralPerimetry{}} (\(p=.036\), \(d_z=.45\)). These differences were small relative to the effect of measurement method. Under both viewing conditions, the implemented Perimetry protocol required approximately \(6\)--\(8\) additional minutes compared with Manual measurement.

\paragraph{Subjective Measures}
As shown in \autoref{fig:completiontime}(b), ART ANOVAs showed that difficulty was affected by measurement method, \(F(1,23)=10.59\), \(p=.003\), with Manual rated as \textit{less} difficult than Perimetry. Confidence ( \autoref{fig:completiontime}(c)) was higher under \textsc{\Eccentric{}} than \textsc{\Central{}} viewing, \(F(1,23)=8.78\), \(p=.007\), and \textit{higher} for Manual than Perimetry, \(F(1,23)=6.72\), \(p=.016\). The interaction was not significant, \(F(1,23)=0.15\), \(p=.702\).

\section{Study 2: Cross-Device and Refitting Evaluation}
The effective FOV available to a user may depend not only on the headset itself, but also on its position relative to the eyes. 
We therefore conducted a smaller follow-up study to examine whether the measurement patterns observed in Study 1 were also present on a different headset and how much the measurements could change when the same headset was removed and refitted.

\subsection{Participants}
Participants from Study 1 were invited to take part in a second study, and eight responded and returned for Study 2. Using the same participants allowed us to examine changes associated with the headset and fitting while holding participant-specific visual characteristics constant.

\subsection{Apparatus}
We used the same apparatus as in Study 1 (\autoref{subsec:study1:Apparatus}), in addition to an HTC Vive Pro Eye, which has integrated eye tracking and a reported 110\textdegree{} diagonal FOV, 2880$\times$1600-pixel resolution, and 90 Hz refresh rate.


\subsection{Procedure}
We used the \Manual{} methods from Study 1 for efficient repeated measurement of effective FOV. Each participant completed three blocks in a fixed order: Meta Quest Pro, HTC Vive Pro Eye, and Meta Quest Pro again after removal and refitting. The Vive Pro Eye block tested whether the findings extended to a second headset, while the two independent Quest Pro fittings assessed sensitivity to refitting.

Before each block, the headset was adjusted for comfort and visual clarity. Participants completed both the \Central{} and \Eccentric{} conditions following the same procedure as in Study 1, with three repetitions per condition.

\subsection{Results}
\subsubsection{Cross-device Replication}

\begin{figure}[t]
    \centering
    \includegraphics[width=0.6\columnwidth]{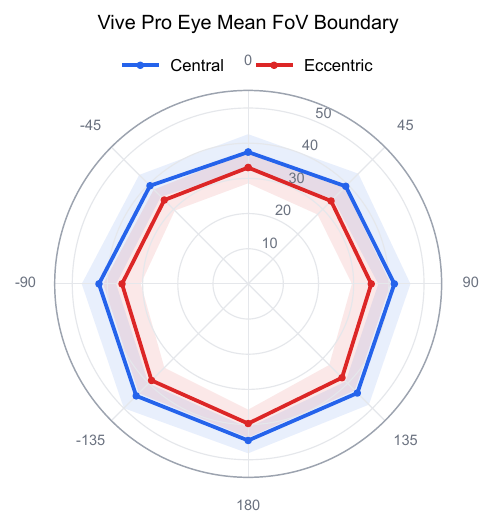}
    \caption{Mean effective FOV boundary measured with the Vive Pro Eye
    under \textsc{Central} and \textsc{Eccentric} viewing. Shading shows 95\% CI.}
    \label{fig:vive_fov}
\end{figure}

The \textsc{Central}--\textsc{Eccentric} difference observed with the
Quest Pro was also present on the Vive Pro Eye (\autoref{fig:vive_fov}).
Horizontal FOV decreased from $81.99^\circ$ ($SD=9.28^\circ$) in
\textsc{Central} to $72.78^\circ$ ($SD=9.13^\circ$) in
\textsc{Eccentric}, a mean difference of $9.21^\circ$, $t(7)=6.29$, $p<.001$.
Vertical FOV similarly decreased from $83.99^\circ$ ($SD=11.08^\circ$)
to $70.86^\circ$ ($SD=12.82^\circ$), a difference of $13.13^\circ$,
$t(7)=6.27$, $p<.001$.
Thus, the reduction in effective FOV under eccentric viewing was
reproduced on a second headset.

\subsubsection{Effect of Headset Refitting}
\begin{figure*}[t]
    \centering
    \includegraphics[width=0.8\textwidth]{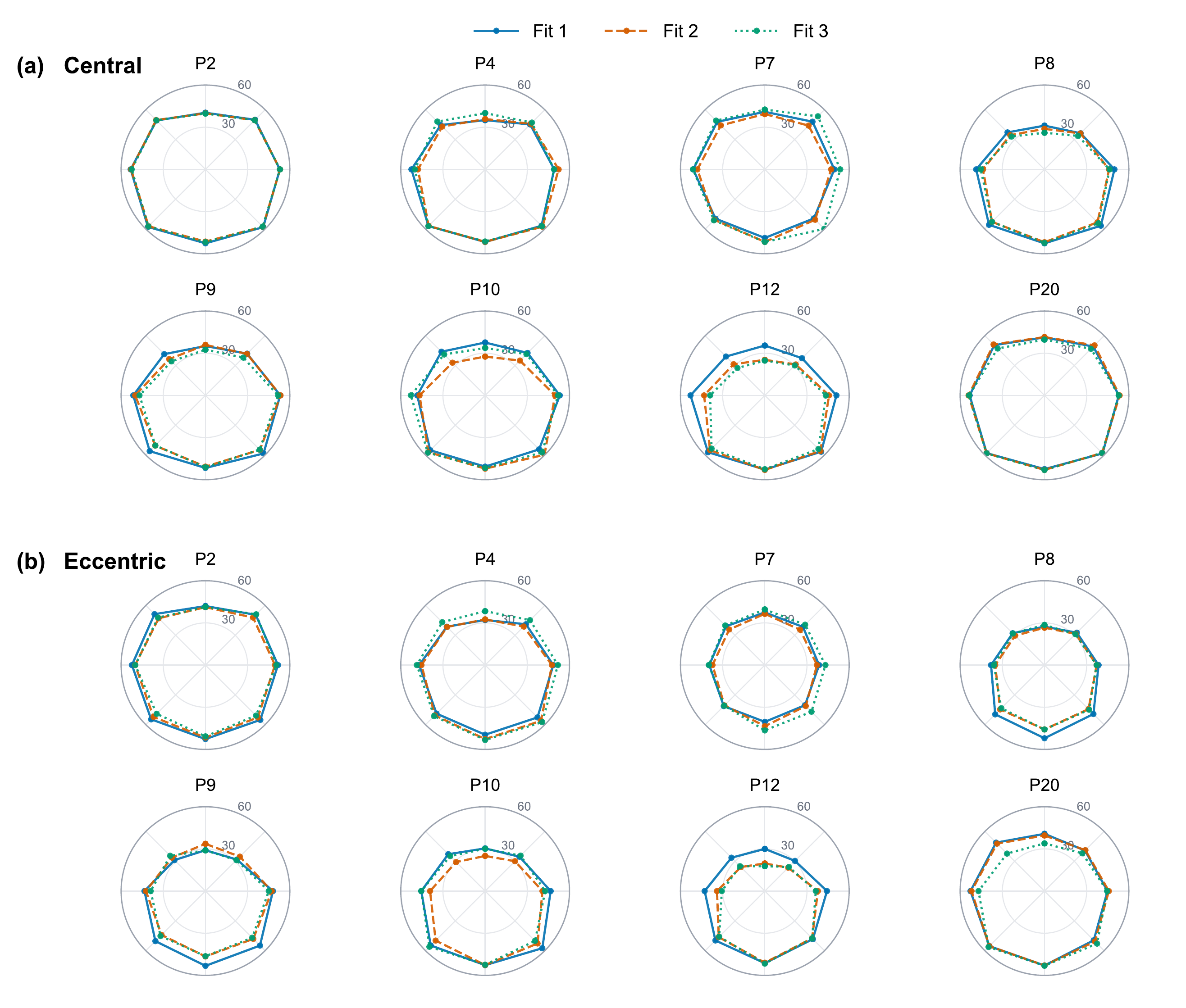}
    \caption{Participant-level effective FOV across three independent Meta Quest Pro fittings.
Eight-bearing contours for Fit~1, Fit~2, and Fit~3 are overlaid for each participant under
(a)~\textsc{Central} and (b)~\textsc{Eccentric} viewing.}
    \label{fig:study2_individual_fit_contours}
\end{figure*}

We compared three independent
Quest Pro fittings for the same eight participants: the original fitting
from Study~1 and two subsequent fittings in Study~2.
Figure~\ref{fig:study2_individual_fit_contours} shows the resulting boundaries for each participant. The degree of overlap varied considerably across
participants and bearings, indicating that refitting can change the
measured effective FOV even for the same user and headset.

Across the three fittings, the mean participant-level bearing-wise range
was $3.82^\circ$ in \textsc{Central}
(95\% CI $[1.94^\circ,5.70^\circ]$)
and $4.59^\circ$ in \textsc{Eccentric}
(95\% CI $[3.59^\circ,5.59^\circ]$).
At individual bearings, the largest observed ranges reached
$13.95^\circ$ and $12.30^\circ$, respectively.

\begin{figure}[t]
    \centering
    \includegraphics[width=\columnwidth]{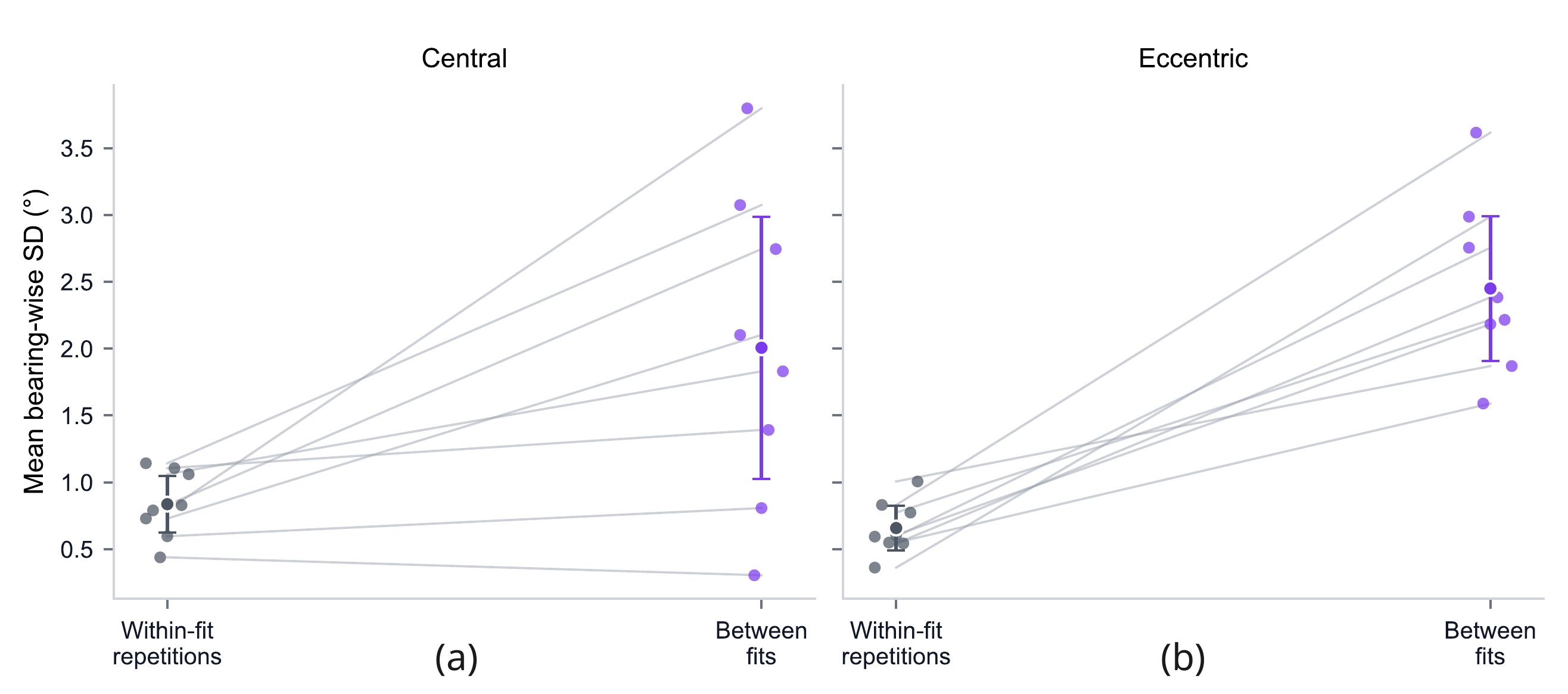}
    \caption{Within- and between-fit variability in effective FOV for the eight returning participants under (a) Central and (b) Eccentric viewing. Each line represents one participant, comparing mean bearing-wise SD across repeated measurements within a fixed fit with SD across three independent fittings.
    }
    \label{fig:quest_fit_consistency}
\end{figure}

To distinguish fitting variability from measurement repeatability, we
compared variability between the three independent fittings with
variability among repeated measurements made without removing the
headset (Figure~\ref{fig:quest_fit_consistency}).
Mean bearing-wise SD increased from $0.84^\circ$ within a fixed fit to
$2.01^\circ$ between fits in \textsc{Central}, and from $0.66^\circ$ to
$2.45^\circ$ in \textsc{Eccentric}.
The median between-/within-fit SD ratio was $2.27$ for
\textsc{Central} and $3.82$ for \textsc{Eccentric}.

Between-fit variability exceeded within-fit variability for 7 of 8
participants under \textsc{Central} viewing and for all 8 participants
under \textsc{Eccentric} viewing. Given the small sample, we assessed
this directional consistency using an exact sign test. The pattern did
not reach significance for \textsc{Central} ($p=.070$), but was
significant for \textsc{Eccentric} ($p=.008$).
These results indicate that independent headset fitting can contribute
variability beyond that observed from simply repeating the FOV
measurement.

\section{Discussion}



\subsection{What Do People Really See Inside VR?}

Across both studies, effective FOV was not fixed by headset model alone. Under
\Central{}--\Manual{} viewing in Study 1, horizontal FOV ranged from 78.9° to
120.3° and vertical FOV from 70.5° to 105.9° despite use of the same headset
and procedure. Eye relief was moderately associated with horizontal FOV, but
substantial variation remained. Refitting the same Quest Pro introduced
additional within-participant variability beyond repeated measurements made
without removing the headset, particularly under \Eccentric{} viewing.
Effective FOV also changed with gaze: boundaries moved inward under
\Eccentric{} viewing in Study 1, and the same pattern was reproduced on the
Vive Pro Eye. Together, these results show that the visible field depends on
the wearer, the headset fit, and where the user is looking. Nominal headset FOV
therefore cannot by itself establish what a participant can actually see.

\subsection{Implications for HCI Studies and Beyond}
Effective FOV is a fundamental property of VR displays and underlies many common experimental paradigms in HCI. Researchers commonly specify stimulus locations in virtual angles or define peripheral and out-of-view regions from a nominal headset FOV. Our results show that the same nominal location can sit at different distances from the effective boundary across users, fittings, and gaze directions. Even modest differences can therefore change the conditions under which participants perceive and interact with the same experimental stimulus.


\paragraph{Peripheral and out-of-view content}
For peripheral interfaces~\cite{choi_kuiper_2022}, visual search, and in-view/out-of-view target
acquisition~\cite {gruenefeld_where_2018,sidenmark_comparing_2023}, angular position alone does not determine whether a target is comfortably visible, close to the display boundary, or already occluded. A cue placed at the same eccentricity can therefore have different visual availability across participants. Individual calibration would allow peripheral positions to be normalised relative to the boundary each participant actually experiences.

Effective FOV may also affect how results from nominal display-width
manipulations are interpreted. Sidenmark et al.~\cite{sidenmark_comparing_2023},
for example, found that increasing screen width from 40° to 70° improved
target-selection performance, whereas increasing it to 100° provided little
additional benefit. Because participant-specific effective FOV was not
measured, some users may not have experienced the full nominal width. This
cannot be established retrospectively, but illustrates effective FOV as a
potential source of uncontrolled variation when studies manipulate or model
peripheral visual availability.


\paragraph{Gaze-based interaction}
Techniques that use eye-in-head eccentricity to define activation regions or
control mappings \cite{zhang2026gazebubble,choi_kuiper_2022,lee2026looking} similarly assume that a given
gaze angle corresponds to a comparable usable region across users. If one
user's effective boundary occurs earlier, a fixed peripheral threshold may lie
close to the display edge or become inaccessible before the intended control
range is reached. LALA~\cite{lee2026looking}, for example, maps larger eye-in-head eccentricities to
stronger viewport rotation. If the display boundary is reached earlier for
some users, they may have less access to the upper part of that control range.
Calibrating gaze thresholds or control profiles to effective FOV can make such
techniques more comparable across users.

\paragraph{What You See Is Not What I See}


\textit{Collaborative VR} often relies on shared viewpoints or visualised FOVs to
establish common visual context \cite{valin2001sharing}. Recent systems expose, manipulate, or explicitly visualise collaborators' views and FOVs to support coordination and awareness~\cite{wang2020view,wang2025teamportal,piumsomboon2019effects}. Yet two
users occupying the same virtual viewpoint can have different effective FOVs,
so content visible to one may lie near or beyond another's boundary. A shared
viewpoint therefore does not necessarily imply a shared view. The same issue
applies to \textit{human--robot collaboration} when a robot reasons about whether an
HMD wearer can see an object or action
~\cite{dougan2020impact,hsu2025integrating, wang2026indicating}. Visibility-aware systems should distinguish the
nominal virtual viewpoint from the visual field actually available to the
wearer.


\paragraph{FOV as an experimental manipulation}
FOV is also commonly manipulated as an experimental variable, for example in studies of visual search~\cite{grinyer2022effects}, human--robot collaboration~\cite{johnson2015can}, distance perception~\cite{masnadi2022effects} and cybersickness~\cite{fernandes2016combating,wu2022adaptive,al2019effect}. These studies typically define FOV using headset specifications or software-controlled apertures. However, software-defined apertures or nominal headset settings may not produce equivalent visual extents when participants begin with different effective
FOVs. A condition labelled with the same FOV can therefore represent different
effective baselines or manipulation magnitudes across participants. Measuring
effective FOV can help make these manipulations comparable and provide a useful
covariate when residual differences remain.

\subsection{Guidelines for VR Experiments}
\label{sec:fov_guidance}

\paragraph{When to measure effective FOV}
Measure each participant's boundary if a change in gaze or headset fit could move a target out of view or alter an FOV manipulation. For stimuli well inside everyone's visible field, a simple visibility check may suffice.

\paragraph{When to require fixation}
Looking towards a peripheral cue changes both its retinal eccentricity and the effective FOV. To test detection at a fixed eccentricity, ask participants to fixate a central marker and measure their \Central{} boundary. Verify fixation with a calibrated eye tracker before cue onset and throughout presentation. Head orientation alone cannot establish fixation.

Choose a fixation window based on the task's tolerance for gaze shifts and the tracker's measured accuracy. Specify when to repeat or exclude trials and report how often this occurred. In Study~1, we restarted \Central{} trials when gaze left the central $8^\circ$. This coarse check could miss smaller shifts relevant to a detection task.

\paragraph{When to allow gaze shifts}
Allow participants to look around during visual search. For a cue that users must first notice and then look at, check its position against both the \Central{} and \Eccentric{} boundaries. In Study~1, a point $45^\circ$ from the centre along the upper-right diagonal fell inside both mean \Manual{} boundaries for 2 of 24 participants, inside only the \Central{} boundary for 6, and outside both for 16. We did not test detection at this location.

\paragraph{What to measure and report}
With the headset fitted for the task, measure the boundary along each target bearing. In our \Manual{} procedure, participants kept both eyes open and moved a $0.8^\circ$ stimulus until its centre met the visible boundary. They completed three passes over eight bearings in random order. After refitting, recheck the relevant bearings and recalibrate the eye tracker if used. Report headset model, fit, IPD, eye relief where available, gaze instructions and boundary means and variability by bearing.

\paragraph{How to preserve the manipulation}
For fixed eccentricities, check that the entire target is visible to each participant. A $2^\circ$-wide target centred at $43^\circ$ extends to $44^\circ$, just $1^\circ$ inside a $45^\circ$ boundary. To vary distance from the edge, place targets relative to each participant's boundary. For FOV manipulations, check that each software aperture fits within the measured field. Beyond the boundary, widening the aperture adds no visible content in that direction.

\paragraph{Data and software}
Study dataset, source code and more for measuring effective FOV can be found in the Digital Appendix (\autoref{sec:digitalAppendix}).

\subsection{Limitations}
Our findings should be interpreted within the scope of the headsets and participants tested. Study~1 used only the Meta Quest Pro, while Study~2 involved eight returning participants and one additional headset, the Vive Pro Eye. The Central--Eccentric difference was reproduced on both devices, but its magnitude may differ for other HMD designs. We sampled the boundary along eight bearings, which captures its overall shape but may miss local variation between directions.

\section{Conclusion}

Effective FOV is not fixed by the headset alone: it varies across users and fittings, and becomes smaller when users look towards the display boundary. 
Averaged across bearings, \Manual{} and \Perimetry{} estimates were equivalent within the predefined $\pm2^\circ$ margin. \Manual{} took substantially less time. For studies and interfaces involving peripheral visibility, gaze interaction, or FOV manipulation, measuring effective FOV can help define stimuli and interaction thresholds relative to what each user can actually see.

\acknowledgments{
This work was supported by the European Research Council (ERC) under the European Union’s Horizon 2020 research and innovation program (Grant No. 101021229 GEMINI: Gaze and Eye Movement in Interaction, and Grant No. 101247164 EyeView360: 360° View Control by Eye Movement for Extended Reality).
}

\section*{Digital Appendix}\label{sec:digitalAppendix}

The digital appendix of this work, which includes source code and compiled version of the user studies, can be found at the following:
\begin{itemize}[noitemsep]
    \item https://github.com/rubyleehs/Effective-FOV-in-VR-Study/releases
    \item https://doi.org/10.5281/zenodo.25500986
\end{itemize}

\bibliographystyle{lib/GEMINI_Workshop/abbrv-doi}

\bibliography{bibliography}
\end{document}